\documentclass{article}
\usepackage{graphicx} %
\usepackage{amsmath,amsfonts,amsthm,verbatim,hyperref,amssymb}
\usepackage[authoryear,round]{natbib}
\usepackage{authblk}

\newcommand{\R}{\mathbb{R}}
\newcommand{\rM}{\mathrm{M}}
\newcommand{\rR}{\mathrm{R}}

\newcommand{\ve}{\mathbf{e}}
\newcommand{\vv}{\mathbf{v}}
\newcommand{\vw}{\mathbf{w}}

\newtheorem{theorem}{Theorem}
\newtheorem*{theorem*}{Theorem}

\newtheorem{proposition}{Proposition}
\newtheorem{lemma}{Lemma}

\theoremstyle{definition}
\newtheorem{definition}{Definition}

\title{Locally adaptive paths in phenotype space}

\author{Benjamin Allen}

\affil{Emmanuel College, Boston MA, USA}

\date{}

\begin{document}
	
\maketitle

\begin{abstract}
	As a population evolves by mutation and natural selection, it traces out a path through the space of possible phenotypes. This work presents a mathematical theory for characterizing which paths are possible under local adaptation. Phenotype space is represented by an arbitrary smooth manifold. Mutations occur rarely, and alter phenotypes by a small amount in any direction. An invasion fitness function quantifies competition between the current resident phenotype and potential mutant phenotypes. A  derivative of this invasion fitness function---which I call the selection differential---characterizes which mutational directions are favored from each point in phenotype space. A locally adaptive path is defined as one that always follows a selectively favored direction. I use this framework to address fundamental questions in evolutionary theory: Does selection always favor increase in some quantity? Are some phenotypes inaccessible from others? Under what conditions does adaptation lead to a single stable phenotype? Remarkably, each of these questions is resolved by application of classical theorems in differential topology. For phenotype spaces of dimension three or higher, it is typically the case that any phenotype is accessible by local adaptation from any other.
\end{abstract}

{\small \begin{quote}
\textbf{Non-specialist summary:} The evolution of a population over time can be thought of as a path through the space of possible phenotypes (observable characteristics). Each step in this path arises by mutation, and must be favored by natural selection. Using tools and theorems from the mathematical field of differential topology, I develop a theory for determining which paths are allowed by natural selection, and which are impossible. I show that if a condition called \emph{integrability} is met, then there is some quantity that  always increases under evolution. If not, a population can, in principle, evolve from any phenotype to any other. These results bring mathematical clarity to a century-old question of whether evolution can be understood as an optimizing process. 
\end{quote}
}

\begin{center}
	\emph{``If the path be beautiful, let us not question where it leads"}
	 --Anatole France
\end{center}
%

\section{Introduction}

Evolutionary theory sets itself an impossible task. It endeavors to make quantitative predictions for what is arguably the  most creative and unpredictable process known to science. 

One way to conceptualize this task is, given a space of possible genotypes or phenotypes, what paths might a population take through this space as it adapts via mutation and natural selection? Already this involves some simplifying assumptions: that the space of possible genotypes or phenotypes is fixed, and that mutation is sufficiently rare and incremental for the population to be characterized as following a particular path through this space. Even so, additional assumptions and simplifications are needed to refine this into a well-defined question.

A common simplification, dating back to \cite{wright1932roles}, is to assign each point $x$ in genotype or phenotype space a  fitness value, $w(x)$, and to suppose that selection always, or almost always, favors mutations with higher fitness than the resident type. In this case, adaptation can be viewed as a process of hill climbing (local optimization) in a fitness landscape \citep{svensson2012adaptive}.

This fitness landscape approach neglects the possibility that a mutation's fitness may depend on which types are already present. To allow for this possibility, the fixed fitness values $w(x)$ may be replaced by an invasion fitness function $w(x^\rM;x^\rR)$, giving the fitness of mutant type $x^\rM$ when the resident type of the population is $x^\rR$. This is the approach taken by adaptive dynamics \citep{dieckmann1996dynamical,metz1996adaptive,dercole2008analysis}, a framework for modeling quantitative trait coevolution. In this approach, each phenotype comprises a particular combination of quantitative trait values. Under the assumptions of rare and incremental mutation, the path of adaptation through phenotype space is modeled by an ordinary differential equation. Unlike in fixed landscape models, adaptive dynamics does not necessarily lead to local optimization of any quantity \citep{metz2008optimise}, but can exhibit a range of dynamical behavior, including cycles \citep{dieckmann1995evolutionary} and chaos \citep{dercole2010chaotic,doebeli2014chaos}.

Adaptive dynamics is a deterministic approximation, which becomes asymptotically exact under a particular combination of the large population, rare mutation, and small mutational step limits \citep{ChampagnatUnifying,baar2017stochastic}. Other limiting regimes lead instead to diffusion process \citep{champagnat2007evolution}, Markov jump process \citep{ChampagnatMicroscopic}, or traveling wave \citep{hallatschek2011noisy} models of evolution through trait sapce \citep{ChampagnatUnifying}. All of these approaches are sensitive to the shape of the mutation kernel---that is, the probability distribution of mutations from a given phenotype. Leimar \citeyearpar{leimar2001evolutionary,leimar2009multidimensional} showed that changing the probability distribution of which mutations arise can significantly alter evolutionary trajectories, making stable fixed points unstable and vice versa. In doing so, Leimar reframed the analysis of adaptive trajectories from a question of prediction to one of possibility---from ``What path will adaptation take under a particular distirbution of mutations?" to ``What paths \emph{can} adaptation take under \emph{any} sequence of mutations?"

Here, inspired by Leimar's reframing, I introduce a mathematical formalism for characterizing which paths through phenotype space are possible under evolutionary adaptation. The motivating principle is that selection does not lead in one particular direction, but rather allows a range of possible directions, depending on the current resident phenotype. This principle can be naturally expressed in the language of differential forms, an  elegant tool from differential topology that is foundational to modern physics \citep{caratheodory1909,cartan1924,frankel2012geometry} and has also proven useful in economics \citep{samuelson1950problem}. Here, a differential form called the \emph{selection differential} characterizes which directions of phenotypic mutation are selected, in the context of a given resident phenotype. The selection differential, denoted $\omega$, can be understood as a directional derivative of the invasion fitness function with respect to the mutant phenotype. When applied to a vector of phenotypic change, the sign of the selection differential indicates whether this change is favored or opposed by selection.

This formalism also generalizes the way that phenotype space is represented. Typically, in adaptive dynamics and other approaches to modeling quantitative trait evolution, one considers a fixed number, $n$, of quantitative traits that can each vary independently between fixed endpoints. This gives the space of possible phenotypes the shape of an $n$-dimensional rectangular box. Here, I allow phenotype space to be any smooth manifold of finite dimension $n$. Such a phenotype space ``looks like" $n$-dimensional Euclidean space around any given phenotype, in that there are $n$ dimensions in which phenotypes may vary. Globally, however, phenotype space may have a non-Euclidean shape, possibly reflecting constraints among quantitative traits that preclude them from varying independently. This topological representation also enables analysis of traits that are not linear but (for example) angular, such as the orientation of stripes. 

Within this setting, I develop a theory of \emph{locally adaptive paths}---paths through phenotype space along which the direction of change is always selectively favored with respect to the current phenotype. The central question is, given a particular invasion fitness function, which locally adaptive paths are possible? In particular, when do such paths lead to local optimization of some quantity, and when do they allow for cycles or other nontrivial dynamical behavior?

It turns out that, to a large extent, these questions are resolved by application of classical theorems in differential topology. In particular, a condition called \emph{integrability} determines whether or not there is some quantity that always increases under local adaptation. This answers questions left open in earlier work \citep{leimar2001evolutionary,leimar2009multidimensional,metz2008optimise}, and brings mathematical clarity to long-running debates over the usefulness of optimization arguments in evolutionary theory \citep{maynardsmith1978optimization,pierce1987eight,parker1990optimality,quenette1992does,svensson2012adaptive}.

Because differential topology lies outside the standard mathematical toolbox of evolutionary theorists, I have included a brief summary of the key definitions and results in Appendix \ref{app:difftop}.

\section{Formalism}
\label{sec:formalism}

I begin by introducing the basic ingredients of the framework, leading to the key definitions of selection differential and locally adaptive path. Throughout, all functions are assumed to be smooth, meaning they  have continuous derivatives to all orders. Prospects for extending the theory to non-smooth functions are considered in the Discussion.

\begin{figure}
	\centering
	\includegraphics[width=0.7\textwidth]{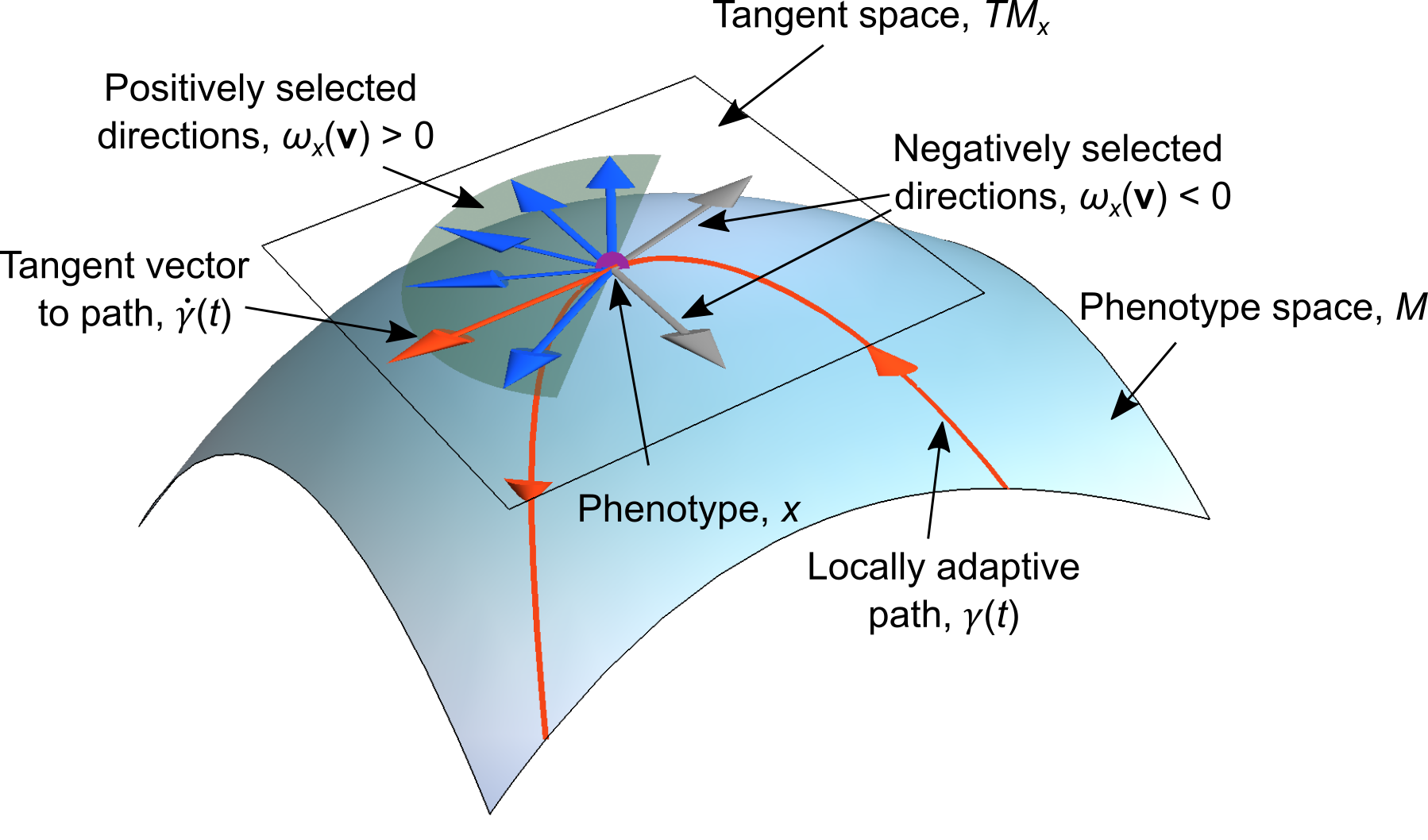}
	\caption{Illustration of formalism. There is a smooth manifold $M$ of possible phenotypes. At each phenotype $x \in M$, there is a tangent space $TM_x$ of possible directions of phenotypic change. The selection differential $\omega$ determines which of these directions selection favors ($\omega_x(\vv)>0$, green half-disc and blue arrows) or opposes ($\omega_x(\vv)>0$, grey arrows). Locally adaptive paths $\gamma(t)$ (red) always travel in directions, $\dot{\gamma(t)}$, that are favored by selection, $\omega_{\gamma(t)}(\dot{\gamma}(t))$.}
	\label{fig:formalism}
\end{figure}

\subsection{Phenotype space}

The space of possible phenotypes is represented by a smooth $n$-dimensional manifold $M$. A manifold is a topological space that ``looks like" flat Euclidean space $\R^n$ near every point, but may have a different global shape (see Appendix \ref{app:difftop} for a formal definition).

Each point $x \in M$ represents a possible phenotype. The dimension, $n$, quantitifies the degrees of freedom by which phenotypes can vary, after all constraints among traits are taken into account. Around each phenotype $x$, one can formulate a system of local coordinates $(x_1,\ldots,x_n)$, with each coordinate represneting an axis of local phenotypic variation. But importantly, there is no preferred or canonical set of coordinates. For example, one may choose coordinates representing body mass and running speed, or alternatively, the lengths of the torso and legs; these may be complementary ways of mapping out the same two-dimensional space of phenotypic variation. 

At each phenotype $x \in M$, the \emph{tangent space},  $TM_x$,  is an $n$-dimensional vector space representing the possible directions of phenotypic change from $x$ (see Appendix \ref{app:tangent}). If $\gamma:\R \to M$ is a smooth mapping, then at each $t \in \R$, the derivative, denoted $\dot{\gamma}(t)$, is a tangent vector in $TM_{\gamma(t)}$. If $\gamma(t)$ represents the evolutionary trajectory of a population through phenotype space, then $\dot{\gamma}(t)$ is the direction of phenotypic change at time $t$. I call such a mapping a \emph{path} if this derivative is never zero:

\begin{definition}
	\label{def:path}
	A \emph{path} is a smooth mapping $\gamma:\R \to M$ such that, for all $t \in \R$, the tangent vector $\dot{\gamma}(t) \in TM_{\gamma(t)}$ is nonzero. A path $\gamma$ is \emph{from} phenotype $x \in M$ if $\lim_{t \to -\infty} \gamma(t)=x$, and is \emph{to} phenotype $y \in M$ if $\lim_{t \to \infty} \gamma(t)=y$.
\end{definition}

\subsection{Invasion fitness}

Let us assume that mutation is rare, so that there is typically a single resident phenotype, $x^\rR \in M$. Suppose, then, that a mutant phenotype $x^\rM \in M$ arises. The outcome of mutant-resident competition is quantified by an \emph{invasion fitness function} $w:M \times M \to \R$. The value of this function, $w(x^\rM; x^\rR)$, is positive if natural selection favors the mutant phenotype, and negative if the mutant phenotype is disfavored. Since any phenotype is selectively neutral against itself, it follows that $w(x;x)=0$ for all $x \in M$.

\subsection{Selection differential}

Let us further assume that mutation is local, meaning that the mutant and resident phenotypes are nearby in $M$. To illustrate, consider a local coordinate system $(x_1, \ldots, x_n)$ on a neighborhood $U$ in $M$, with $(x^\rM_1, \ldots, x^\rM_n)$ and $(x^\rR_1, \ldots, x^\rR_n)$ denoting the coordinates of the mutant and resident phenotype, respectively. If the mutant phenotype $x^\rM$ differs from the resident phenotype $x^\rR=x$ in each coordinate $i$ by a small amount $\Delta x_i = x_i^\rM - x_i^\rR$, the invasion fitness of the mutant can be linearly approximated as 
\begin{equation}
	\label{eq:wlinear}
	w(x^\rM;x^\rR) \approx  \sum_{i=1}^n\frac{\partial w}{\partial x_i^\rM}\Big|_{x^\rM=x^\rR=x} \, \Delta x_i.
\end{equation}
Replacing the finite differences $\Delta x_i$ by differentials $dx_i$ leads to our first expression for the selection differential:
\begin{equation}
	\label{eq:dwMx}
	\omega = \sum_{i=1}^n\frac{\partial w}{\partial x_i^\rM}\Big|_{x^\rM=x^\rR=x} \, dx_i.
\end{equation}
In the language of differential topology, $\omega$ is a differential 1-form on $M$ (see Appendix \ref{app:forms}). This means that that $\omega$ associates, to each phenotype $x \in M$, a linear function $\omega_x$ on the tangent space $TM_x$. If the tangent vector $\vv \in TM_x$ is given in local coordinates by $\vv=(v_1, \ldots, v_n)^\top$, then the linear function $\omega_x$ is given by
\begin{equation}
	\omega_x(\vv) = \sum_{i=1}^n\frac{\partial w}{\partial x_i^\rM}\Big|_{x^\rM=x^\rR=x} \, v_i.
\end{equation}
Written this way, $\omega_x(\vv)$ can be understood as a directional derivative of the invasion fitness $w(x^\rM;x^\rR)$ as the mutant phenotype $x^\rM$ deviates from the resident phenotype $x^\rR=x$ in direction $\vv$. That is, $\omega_x(\vv)$ quantifies the invasion fitness of a small mutation in direction $\vv$ from $x$. Although the quantities $\frac{\partial w}{\partial x_i^\rM}\big|_{x^\rM=x^\rR=x}$ and $v_i$ depend on the choice of local coodinate system, the overall value of $\omega_x(\vv)$ does not. In fact, the interpretation of $\omega$ as a directional derivative leads to a coordinate-free expression, which I take as the ``official" definition:
\begin{definition}
	\label{def:omega}
	The \emph{selection differential}, $\omega$, is the differential 1-form on $M$ characterized by the property that, for each point $x \in M$ and each path $\gamma:\R \to M$ with $\gamma(0) = x$,
	\begin{equation}
		\frac{d w(\gamma(t);x)}{dt}\Big|_{t=0} = \omega_x(\dot{\gamma}(t)).
	\end{equation}
\end{definition}

The selection differential is a natural representation of the selective landscape experienced by mutants nearby to each resident phenotype. A mutation in direction $\vv$ from $x$ is favored if $\omega_x(\vv)>0$, and disfavored if $\omega_x(\vv)<0$.

In a given local coordinate system, $\omega_x(\vv)$ can be written as a dot product of $\vv$ with the vector $\nabla^\rM_x= \big(\frac{\partial w}{\partial x_1^\rM}, \ldots  \frac{\partial w}{\partial x_1^\rM}\big)^\top\big|_{x^\rM=x^\rR=x}$. The vector field $\nabla^\rM$ is known in adaptive dynamics as the ``selection gradient"  \citep{dieckmann1996dynamical}. However, both the the selection gradient and the dot product depend on the choice of local coordinate system (or, more generally, on the choice of Riemannian metric; see Appendix \ref{app:Riemann}), whereas the selection differential does not. This makes the selection differential a more natural tool for analyzing local selection in phenotype space. In the language of differential geometry, the selection gradient and selection differential are related to each other by the musical isomorphism; see Appendices \ref{app:Riemann} and \ref{app:AD} for details.


Can any differential 1-form on $M$ can be realized as the selection differential of some invasion fitness function $w(x^\rM; x^\rR)$? The answer is yes, in infinitely many ways. For example, in a local coordinate system, an arbitrary 1-form $\omega$ can be written as $\omega = \sum_{i=1}^n f_i(x) \, dx_i$. One can then formulate the invasion fitness function
\begin{equation}
	w(x^\rM; x^\rR) = \sum_{i=1}^n f_i \left(x^\rR \right)  \left(x_i^\rM - x_i^\rR\right),
\end{equation}
which has $\omega$ as its corresponding selection differential.


\subsection{Locally adaptive paths}

We are now in a position to characterize locally adaptive paths through phenotype space. The defining property is that such paths always travel in a direction that is favored by natural selection:

\begin{definition}
	\label{def:locadapt}
	A path $\gamma$ is \emph{locally adaptive} if, for all $t \in \R$,
	\begin{subequations}
	\label{eq:adaptive}
	\begin{equation}
		\label{eq:omegagammadot}
		\omega(\dot{\gamma}(t))> 0,
	\end{equation}
	or equivalently,
	\begin{equation}
		\frac{\partial w(\gamma(s); \gamma(t))}{\partial s}  \Big|_{s=t} > 0.
	\end{equation}
\end{subequations}
\end{definition}

This notion is equivalent to what \cite{leimar2009multidimensional} called ``gradualistic adaptive paths". An illustration is provided in Figure \ref{fig:examples}(a). For any locally adative path, mutant phenotypes slightly further along the path are favored over the current resident phenotype. That is, for each $t \in \R$, a  phenotype $\gamma(t+\epsilon)$ is favored over the phenotype $\gamma(t)$, in the sense $w(\gamma(t+\epsilon), \gamma(t))>0$, for all sufficiently small $\epsilon>0$. This property holds only for \emph{nearby} mutant phenotypes, however; there is no guarantee that \emph{all} mutant phenotypes further along the path are favored over the resident phenotype.

\subsection{Singular phenotypes}
\label{sec:singphen}

Singular pheontypes, at which the selection differential vanishes, play an important role characterizing adaptive evolution \citep{geritz1998evolutionarily, leimar2009multidimensional}.

\begin{definition}
	A \emph{singular phenotype} is a phenotype $x^* \in M$ at which $\omega_{x^*}=0$. Equivalently, $x^* \in M$ is singular if and only if, in any local coordinate system in a neighborhood of $x^*$, $\frac{\partial w}{\partial x_i^\rM}\big|_{x^\rM=x^\rR=x^*}=0$ for each $i \in \{1, \ldots, n\}$. 
\end{definition}

At a singular phenotype, selection does not, to first-order approximation, favor any particular direction of change. According to Definition \ref{def:locadapt}, a locally adaptive path may never pass through a singular point, although it may start or end at one.

Given a coordinate system $(x_1, \ldots, x_n)$ around a singular phenotype $x^*$, the local behavior of the invasion fitness function $w$ is characterized by the Hessian matrix
\begin{equation}
	H^{\rM \rM}_{x^*} = \begin{pmatrix}
		\frac{\partial^2 w}{(\partial x_1^\rM)^2} & \cdots & \frac{\partial^2 w}{\partial x_1^\rM \, \partial x_n^\rM}\\
		\vdots & \ddots & \vdots\\
		\frac{\partial^2 w}{\partial x_n^\rM \, \partial x_1^\rM} & \cdots & \frac{\partial^2 w}{(\partial x_n^\rM)^2}
	\end{pmatrix}\Bigg|_{x^\rM=x^\rR=x^*}
\end{equation}
and the matrix of mixed partials
\begin{equation}
	H^{\rM \rR}_{x^*} = \begin{pmatrix}
		\frac{\partial^2 w}{\partial x_1^\rM \partial x_1^\rR} & \cdots & \frac{\partial^2 w}{\partial x_1^\rM \, \partial x_n^\rM}\\
		\vdots & \ddots & \vdots\\
		\frac{\partial^2 w}{\partial x_n^\rM \, \partial x_1^\rM} & \cdots & \frac{\partial^2 w}{\partial x_n^\rM\, \partial x_n^\rR}
	\end{pmatrix}\Bigg|_{x^\rM=x^\rR=x^*}
\end{equation}
The third such matrix, $H^{\rR \rR}_{x^*}$, of resident-resident partials $\frac{\partial^2 w}{\partial x_i^\rR \partial x_j^\rR}$, is determined by $H^{\rM \rM}_{x^*}$ and $H^{\rM \rR}_{x^*}$ as a consequence of the relation $w(x;x)=0$. A particularly important role is played by the Jacobian matrix $J_{x^*} = H^{\rM \rM}_{x^*} + H^{\rM \rR}_{x^*}$, whose entries are
\begin{equation}
	\label{eq:J}
	(J_{x^*})_{ij} = \frac{\partial}{\partial x_j} \left( \frac{\partial w}{\partial x_i^\rM}\Big|_{x^\rM=x^\rR=x} \right)\bigg| _{x=x^*} = \left( \frac{\partial^2 w}{\partial x_i^\rM \partial x_j^\rM} + \frac{\partial^2 w}{\partial x_i^\rM \partial x_j^\rR}\right) \bigg|_{x^\rM=x^\rR=x^*}.
\end{equation}

I introduce a standing assumption here that, for all singular phenotypes $x^*$, the matrices $H^{\rM \rM}_{x^*}$,  $H^{\rM \rR}_{x^*}$, and $J_{x^*}$ all have full rank. This property does not depend on the local coordinate system, and can always be arranged via an arbitrarily small change in the invasion fitness function $w$. With this assumption in force, all singular phenotypes are isolated,~i.e. contained within some neighborhood that has no other singular phenotypes.

\subsection{Relationship to adatpive dynamics}
\label{sec:AD}

The framework developed here is compatible with the adaptive dynamics approach to quantitative trait evolution \citep{dieckmann1996dynamical,metz1996adaptive,dercole2008analysis}, but asks a different set of questions. Both approaches characterize adaptive paths arising from a given invasion fitness function $w(x^\rM, x^\rR)$. But while adaptive dynamics predicts a specific trajectory from any initial phenotype, the present approach only characterizes which paths are possible.

In order to predict a specific trajectory, adaptive dynamics requires a second ingredient: a mutation kernel specifying the probability distribution of mutations from a given phenotype $x$. Such a mutation kernel is assumed to be symmetric (a mutation in direction $\vv$ is equally likely as one in direction $-\vv$) and positive definite (all sufficiently small mutational steps have nonzero probability density). Given both an invasion fitness function and a mutation kernel, evolutionary trajectories are modeled as solutions to an ordinary differential equation, known as the canonical equation of adaptive dynamics \citep{dieckmann1996dynamical}.

In Appendix \ref{app:AD}, I recast the canonical equation of adaptive dynamics in differential geometry language, and show that every solution of this equation is a locally adaptive path. The converse, interestingly, is false: Not every locally adaptive path is realizable as a solution to the canonical equation of adaptive dynamics. On the contrary, \cite{leimar2009multidimensional} showed that positive-definiteness of the mutation kernel places a nontrivial constraint on which paths can be realized under the canonical equation. I will return to this issue in Section \ref{sec:stability}.

\section{Examples}
\label{sec:examples}

\begin{figure}
	\centering
	\begin{tabular}{c c c}
		\includegraphics[width=0.3\textwidth]{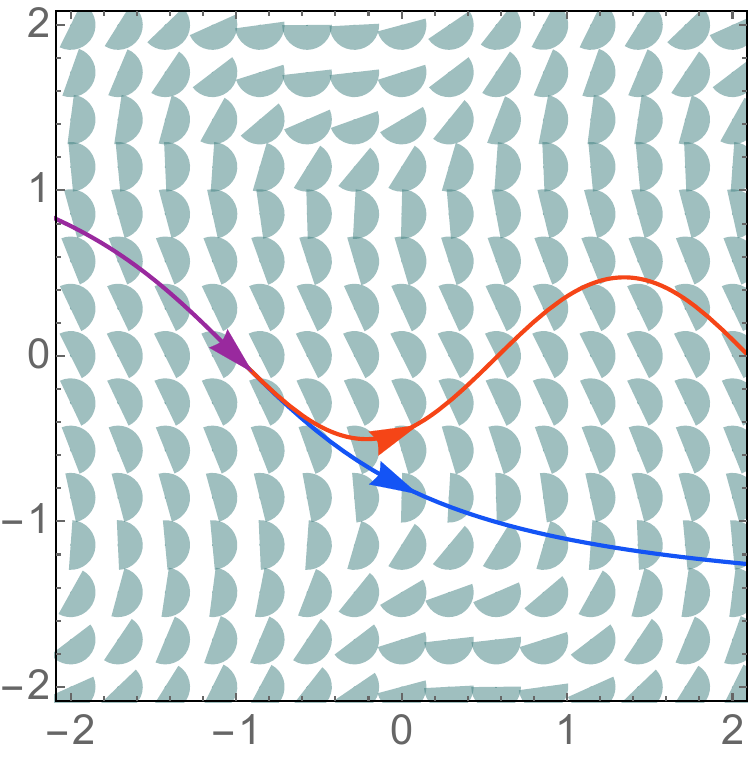} & 
		\includegraphics[width=0.3\textwidth]{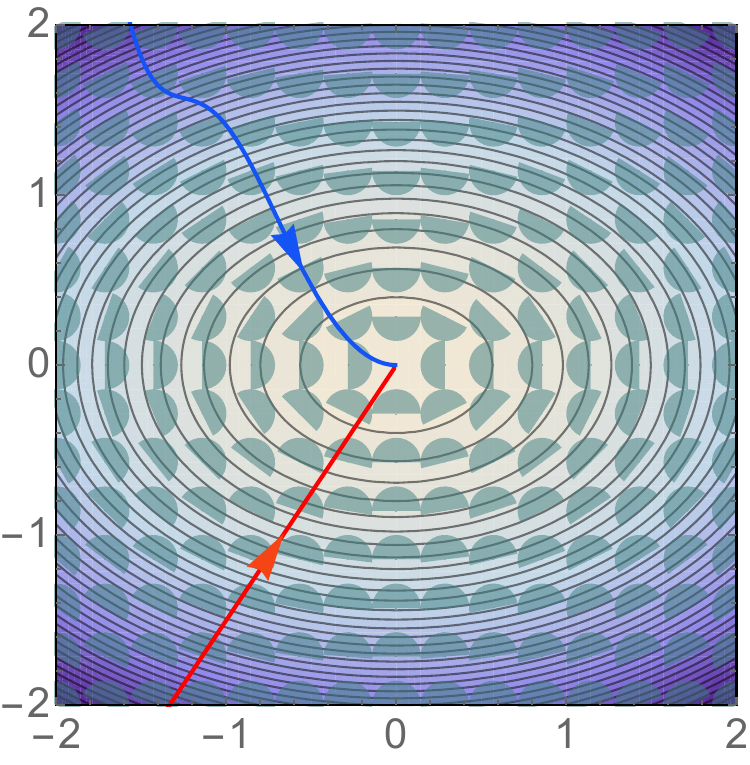} &
		\includegraphics[width=0.3\textwidth]{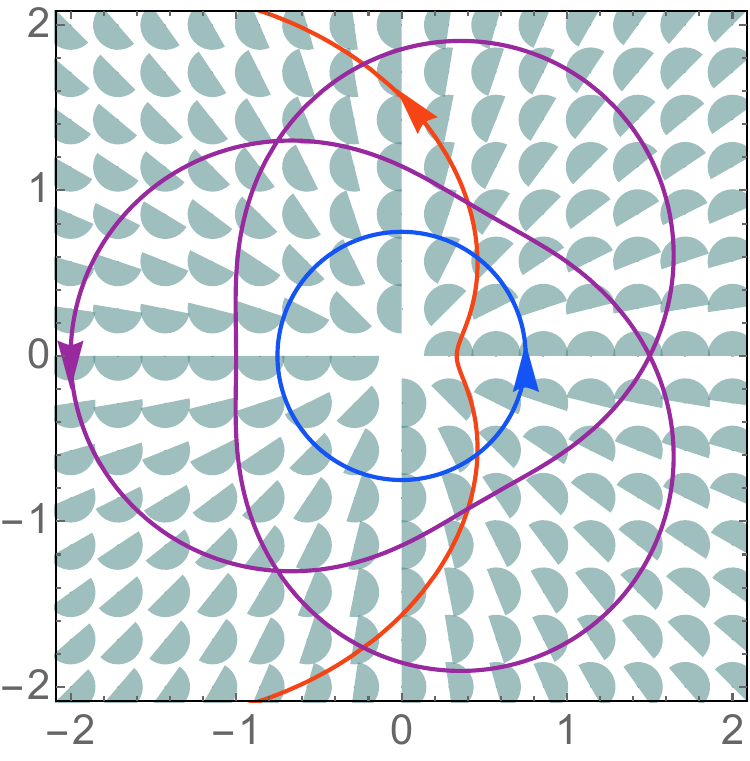}\\
		(a) & (b) & (c)
	\end{tabular}
	\caption{Selection differentials and locally adaptive paths on $\R^2$. Half-discs reprsent positively selected directions (meaning those with $\omega_x(\vv)>0$) at each point. (a) Illustration of two locally adaptive paths diverging. (b) First example, with fitness function \eqref{eq:wexample1}. Shading and contours illustrate the function $f(x_1, x_2) = -\frac{1}{2}x_1^2 - x_2^2$, for which $df=\omega$. Here, locally adaptive paths must increase the value of $f$, which is maximized at $(0,0)$. (c) Second example, with fitness function \eqref{eq:wRQ}. All locally adaptive travel counterclockwise around the origin, and can be parameterized in the form \eqref{eq:gammaRQ}. The curves shown have $r(t)=3/4$ (blue), $r(t)=\frac{1}{2}t^2+\frac{1}{3}$ (red), and $r(t)=(3 + \sin(3\pi t/2))/2$ (purple).}
	\label{fig:examples}
\end{figure}

I introduce two examples to illustrate the formalism and motivate key theoretical concepts. First, on the two-dimensional phenotype space $M=\R^2$, consider the invasion fitness function 
\begin{equation}
	\label{eq:wexample1}
	w \left(x^\rM_1, x^\rM_2; x^\rR_1, x^\rR_2 \right) = x_1^\rR \left(x^\rR_1 - x^\rM_1\right)  + 2 x^\rR_2 \left(x^\rR_2 - x^\rM_2 \right).
\end{equation}
The corresponding selection differential is
\begin{equation}
	\omega = -x_1\, dx_1 - 2 x_2 \, dx_2.
\end{equation}
This example is illustrated in Figure \ref{fig:examples}(b). This selection differential is \emph{exact}, meaning it can be written as $\omega = df$, where $f(x_1, x_2) = -\frac{1}{2}x_1^2 - x_2^2$ and $d$ denotes exterior derivative (see Appendix \ref{app:difftop} for definitions). Consequently, for any path $\gamma$, 
\begin{equation}
	\label{eq:omegadfgamma}
	\omega(\dot{\gamma}(t)) = df(\dot{\gamma}(t)) = \frac{d}{dt} f(\gamma(t)).
\end{equation} 
It follows that any locally adatpive path must travel in the direction of increasing $f$. Since $f$ has a unique global maximimum at the singular phenotype $(0,0)$, local adaptation must tend toward this phenotype in some sense. This observation will be formalized in Section \ref{sec:stability}.

As a second example, also on $M=\R^2$, consider the invasion fitness function
\begin{equation}
	\label{eq:wRQ}
	w \left(x_1^\rM, x_2^\rM; x_1^\rR, x_2^\rR \right) = x_2^\rM x_1^\rR - x_1^\rM x_2^\rR.
\end{equation}
The corresponding selection differential is 
\begin{equation}
	\omega = - x_2 \, dx_1 + x_1 \, dx_2.
\end{equation}
As with the first example, the origin, $(0,0)$, is a singular phenotype. For any smooth, strictly positive function $r(t)$ be any, consider the path
\begin{equation}
	\label{eq:gammaRQ}
	\gamma(t) = \begin{pmatrix}r(t) \cos t \\ r(t) \sin t \end{pmatrix},
\end{equation}
which travels counterclockwise around the origin at distance  $r(t)$. Any such path is locally adaptive, since  $\omega(\dot{\gamma}(t))=r'(t)^2>0$. Conversely, any locally adaptive path must always travel counterclockwise around the origin, and can therefore be written in the form \eqref{eq:gammaRQ} upon reparameterization of the $t$ variable. Examples are shown in Figure \ref{fig:examples}(c).

In particular, if $r(t)$ is constant, or has period equal to a rational mutiple of $\pi$, then $\gamma(t)$ is periodic. In this case, the population  evolves in a cycle, ever returning to the same sequence of phenotypes. This phenomenon is known as a Red Queen cycle \citep{dieckmann1995evolutionary,khibnik1997three}. The phrase ``Red Queen", introduced to evolutionary theory by \cite{van1973new}, comes from Lewis Carroll's \emph{Through the Looking Glass} \citeyearpar{carroll1871through}, in which the Red Queen tells Alice ``Now, here, you see, it takes all the running you can do, to keep in the same place". 

Unlike in the first example, there cannot be any function $f:\R^2\to \R$ that always increases along any adaptive path, as this is incompatible with return to a previous phenotype. However, within any neighborhood $U \subseteq \R^2$ that does not contain the origin, the angle $\theta$ formed by the phenotype $(x_1,x_2)$, the origin, and the positive $x_1$-axis must increase along any locally adaptive path, since such paths must always travel counterclockwise. Note that this angle $\theta$ cannot be extended to all of $\R^2$ without either being multi-valued (i.e. only defined up to a multiple of $2\pi$), or else having a discontinuous jump somewhere. 

\section{Adaptation functions}
\label{sec:adaptfunc}

Under what conditions does selection favor increase in some quantity? This question has been raised repeatedly within adaptive dynamics \citep{meszena2001evolutionary,metz2008optimise,gyllenberg2011necessary} and in the wider context of debates over the utility of optimization arguments in evolutionary theory \citep{maynardsmith1978optimization,pierce1987eight,parker1990optimality,edwards2007maximisation,heifetz2007maximize,svensson2012adaptive,birch2016natural}. 

In the present context, one can ask if there is any function that must increase along any locally adaptive path. If so, let us call it an \emph{adaptation function}:

\begin{definition}
	For an open set $W\subseteq M$, an \emph{adaptation function} is a smooth function $f:W \to \R$ with the property that, for each path $\gamma$, $\omega(\dot{\gamma}(t))$ has the same sign as $\frac{d}{dt} f(\gamma(t))$ for all $t \in \R$.
\end{definition}

If an adaptation function $f$ exists, then a path $\gamma$ is locally adaptive if and only if it increases the value of $f$, meaning $\frac{d}{dt} f(\gamma(t))>0$, for all $t$.  For the first example of Section \ref{sec:examples}, $f(x_1, x_2) = -\frac{1}{2}x_1^2 - x_2^2$ is an adaptation function on all of $M=\R^2$. For the second example, there is no adaptation function on all of $\R^2$, but the angle $\theta$ serves as an adaptation function on any neighborhood not containing the origin. In general, if a Red Queen cycle exists within any open set $W \subseteq M$, then there cannot be an adaptation function on $W$, and vice versa.


The question, then, is to find necessary and sufficient conditions on the selection differential $\omega$---and, by extension, on the invasion fitness function $w$---for an adaptation function to exist. A sufficient condition is that $\omega$ is exact, meaning that $\omega = df$ for some function $f$, where $d$ denotes exterior derivative (see Appendix \ref{app:difftop}). In this case, Eq.~\eqref{eq:omegadfgamma} holds and $f$ is an adaptation function. Within a local neighborhood $U \subseteq M$, exactness is equivalent to the condition $d\omega=0$, which itself is equivalent to $\frac{\partial^2 w}{\partial x_i^\rM \partial x_j^\rR} = \frac{\partial^2 w}{\partial x_j^\rM \partial x_i^\rR}$ for all pairs of indices $i,j \in \{1, \ldots, n\}$. 

But $\omega$ need not be exact for an adaptation function to exist. Instead of $\omega = df$, one could more generally have $\omega = h \, df$ for some strictly positive function $h:M \to \R$. In this case, $\frac{d}{dt} f(\gamma(t))$ and $\omega(\dot{\gamma}(t))$ still have the same sign, and so $f$ is again an adaptation function. The condition $\omega = h \, df$ was previously identified by Leimar (\citeyear{leimar2001evolutionary,leimar2009multidimensional}), albeit in terms of the selection gradient (see Section \ref{sec:AD}) rather than the selection differential. 

When do such $h$ and $f$ exist? The answer is provided by the Frobenius Integrability Theorem, a fundamental result in differential topology \citep{frobenius1877uber,flanders1963differential,frankel2012geometry}. The needed condition is called \emph{integrability}, and can be expressed as 
\begin{subequations}
	\label{eq:integrable}
\begin{equation}
	\label{eq:integrable1}
	\omega \wedge d\omega = 0.
\end{equation}
Above $\wedge$ denotes wedge product; see Appendix \ref{app:difftop}. In a local coodinate system $(x_1, \ldots, x_n)$, Condition \eqref{eq:integrable1} is equivalent to the condition that, for all triples of distinct indices $i,j,k \in \{1, \ldots, n\}$, 
\begin{multline}
	\label{eq:ijk}
	\left(\frac{\partial w}{\partial x_i^\rM} \right)  
	\left(  \frac{\partial^2 w}{\partial x_j^\rM \partial x_k^\rR}  - \frac{\partial^2 w}{\partial x_k^\rM \partial x_j^\rR}\right)\\
	+ \left(\frac{\partial w}{\partial x_j^\rM} \right)  
	\left(  \frac{\partial^2 w}{\partial x_k^\rM \partial x_i^\rR}  - \frac{\partial^2 w}{\partial x_i^\rM \partial x_k^\rR}\right)\\
	+ \left(\frac{\partial w}{\partial x_k^\rM} \right)  
	\left(  \frac{\partial^2 w}{\partial x_i^\rM \partial x_j^\rR}  - \frac{\partial^2 w}{\partial x_j^\rM \partial x_i^\rR}\right) = 0,
\end{multline}
with all derivatives taken at $x^\rM=x^\rR = x$. This equivalence is established in Appendix \ref{app:ijk}.
\end{subequations}

The first main result of this work is that, away from singular phenotypes, Condition \eqref{eq:integrable} (in either form) is  necessary and sufficent for there to be an adaptation function:

\begin{theorem}
	\label{thm:adaptfunc}
	Let $U$ be a neighborhood in $M$ that contains no singular phenotypes. An adaptation function exists on $U$ if and only if Condition \eqref{eq:integrable} holds for all $x \in U$.
\end{theorem}

The proof (in Appendix \ref{app:adaptfunc}) is a direct application of the Frobenius Integrability Theorem. With this result, Condition \eqref{eq:ijk} provides a convenient way to check whether an adaptation function exists. If so, the adpatation function $f$ can be constructed by the method of integrating factors, which amounts to finding a postive function $h$ such that $\omega = h \, df$. A description of this method can be found, for example, in Chapter 1.6 of \cite{sneddon2013elements}.

The second main result shows that when Condition \eqref{eq:integrable} is violated, selection can lead, at least locally, from any phenotype to any other:

\begin{theorem}
	\label{thm:access}
	Suppose Condition \eqref{eq:integrable} does not hold at some non-singular phenotype $x \in M$. Then there is some neighborhood $U$ of $x$ such that every pair of phenotypes in $U$ are mutually accessible via locally adaptive paths in $U$.
\end{theorem}

This result (proven in Appendix \ref{app:adaptfunc}) is a variation of a result that \cite{caratheodory1909} proved in the course of establishing an axiomatic foundation for thermodynamics. It suggests that, when Condition \eqref{eq:integrable} is violated, selection can always find a path from any phenotype to any other nearby one. In particular, Red Queen cycles always exist in any neighborhood around a non-singular phenotype.

From the above results, the existence of adaptation functions and Red Queen cycles can be characterized according to the dimension of phenotype space:
\begin{itemize}
	\item In dimension $n=1$, Condition \eqref{eq:integrable} always holds. There are only two phenotype spaces up to diffeomorphism (topological equivalence): the real line $\R$ and the circle.
	\begin{itemize}
		\item On the real line $\R$, one can always define an adaptation function on the entire phenotype space by
		\begin{equation}
			\label{eq:1Dadapt}
			f(x) = \int_0^x \left( \frac{\partial w}{\partial x^\rM}\Big|_{x^\rM=x^\rR=y} \right) dy.
		\end{equation}
		So for linear one-dimensional phenotype spaces, there is always some quantity that must increase under local adatpation.
		\item On the circle, adaptation functions exist locally, but not always globally. Around any phenotype $x$, one can choose local coordinate system on a neighborhood $U$, and construct an adaptation function on $U$ according to Eq.~\eqref{eq:1Dadapt}. However, these local adaptation functions may not extend to the entire circle. For example, on the unit circle $x_1^2+x_2^2=1$ with the invasion fitness function \eqref{eq:wRQ}, any path that traverses the circle counterclockwise is a Red Queen cycle. This precludes the existence of a global adaptation function, and suggests that angle-valued traits (e.g. stripe orientation) may, in princple, be subject to Red Queen cycles. 
	\end{itemize}
	\item In dimension $n=2$, Condition \eqref{eq:integrable} again holds for all invasion fitness functions. Adaptation functions exist locally away from singular phenotypes, but not necessarily globally. Around singular phenotypes, Red Queen cycles can exist, as in the second example of Section \ref{sec:examples}. 
	\item In dimensions $n \ge 3$, Condition \eqref{eq:integrable} is nongeneric, meaning that it constrains the space of possible second partials of $w$ to a subspace of lower dimension. So in the generic case, Condition \eqref{eq:integrable} holds, if anywhere, at only an isolated set of points. In this case, by patching together the neighborhoods guaranteed by Theorem \ref{thm:access}, it follows that \emph{any phenotype is accessible from any other via locally adaptive paths.}
\end{itemize}


\section{Stability of singular phenotypes}
\label{sec:stability}

Singular phenotypes may, or may not, represent potential rest points of long-term evolution \citep{geritz1998evolutionarily}. Whether they do depends on their stability properties with regard to local adaptation. However, there are multiple non-equivalent notions of stability that may apply.

\subsection{Evolutionary stability}

One notion, called \emph{evolutionary stability}, asserts that the singular phenotype is univadable by nearby mutant phenotypes:

\begin{definition}
	A singular phenotype $x^* \in M$ is \emph{evolutionary stable} if there is some neighborhood $U$ of $x^*$ such that $w(x;x^*)<0$ for each $x \in U \setminus \{x^*\}$.
\end{definition}

A singular phenotype $x^*$ is evolutionarily stable if and only if the matrix $H^{\rM \rM}_{x^*}$ is negative definite \citep{leimar2009multidimensional}. (Recall from Section \ref{sec:singphen} the standing assumption that $H^{\rM \rM}_{x^*}$, $H^{\rM \rR}_{x^*}$, and $J_{x^*}$ all have full rank.) This property does not depend on the local coordinate system since, if $H$ is symmetric and negative definite, so is $M^{-1} H M$ for any invertible matrix $M$.

It is counterintuitive, yet often observed \citep{eshel1983evolutionary,nowak1990inaccessible,christiansen1991conditions,geritz1998evolutionarily}, that evolutionary stability does not imply stability in a dynamical sense, nor vice versa. Indeed, a singular phenotype may be evolutionarily stable and yet have no locally adaptive paths leading to it. For one-dimensional phenotype space, this occurs whenever $\frac{\partial^2w}{(\partial x^\rM)^2}<0$ and $\frac{\partial^2w}{(\partial x^\rM)^2}+\frac{\partial^2w}{\partial x^\rM \partial x^\rR} >0$ at $x^\rM=x^\rR=x^*$ in local coordinates. An example on $M=\R$ is given by the invasion fitness function
\begin{equation}
	\label{eq:ESSnotCSS}
	w(x^\rR;x^\rM) = -(x^\rM)^2 + 3x^\rM x^\rR - 2(x^\rR)^2.
\end{equation}
The corresponding selection differential is $\omega=x \, dx$. The singular phenotype $x^*=0$ is evolutionarily stable, yet all locally adaptive paths lead away from it. 

It is also worth noting that evolutionary stability is defined in terms of the invasion fitness function $w$, and cannot be determined from the selection differential alone. On the contrary, two different fitness functions may induce the same selection differential, with the same singular phenotype $x^*$, yet $x^*$ is evolutionarily stable in one case and not in the other. For example, the invasion fitness function $w(x^\rR;x^\rM)=x^\rM x^\rR$ has the same selection differential as Eq.~\eqref{eq:ESSnotCSS}, $\omega=x \, dx$, but in this case the singular phenotype $x^*=0$ is not evolutionarily stable.

\subsection{Strong convergence stability}

\begin{figure}
	\centering
	\begin{tabular}{c c}
		\includegraphics[width=0.4\textwidth]{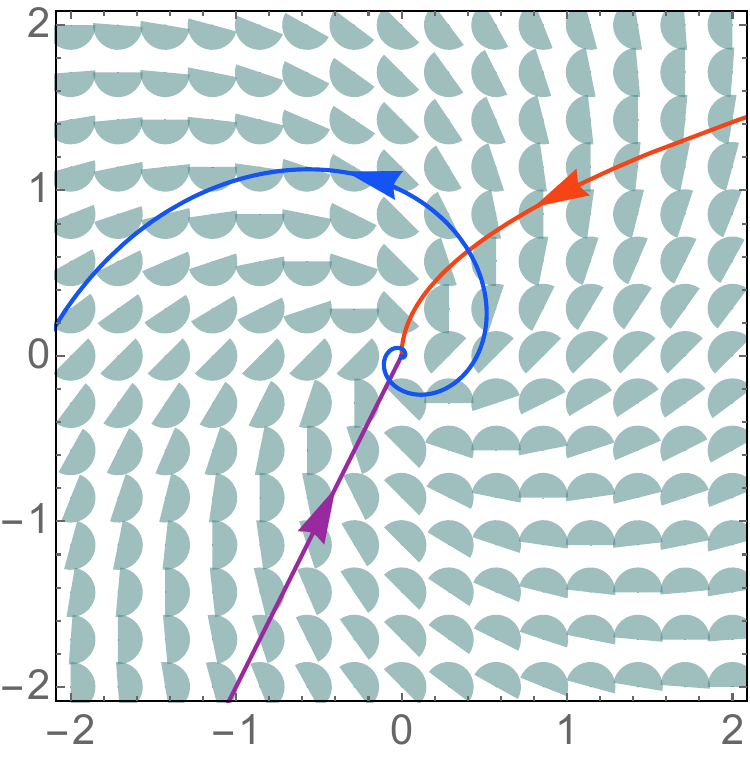} & 
		\includegraphics[width=0.4\textwidth]{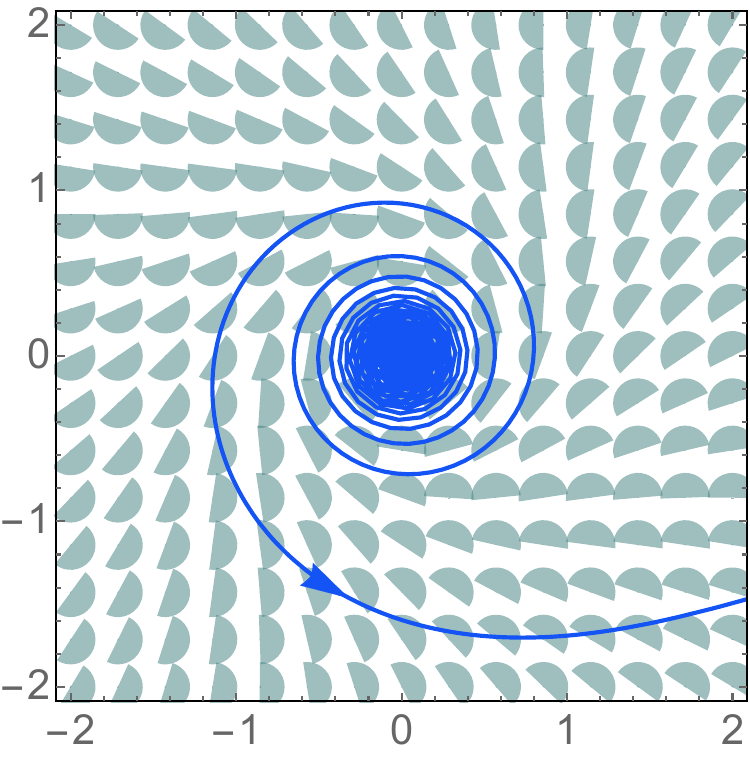}
	\end{tabular}
	\caption{Spiral escape from a strongly convergence stable phenotype. (a) For the invasion fitness function \eqref{eq:wspiral1}, the origin is strongly convergence stable. There is no locally adaptive path away from the origin with a well-defined direction vector at the origin. However, escape is possible by a spiral path such as that given by \eqref{eq:spiral1} and shown here. (b) The invasion fitness function \eqref{eq:wcounter} satisfies the integrability condition \eqref{eq:integrable}, and has a strongly convergence stable phenotype at the origin. Nevertheless, escape is still possible by the locally adaptive spiral path \eqref{eq:gcounter}, shown here. According to Theorem \ref{thm:absolute}, such counterexamples can only occur on two-dimensional phenotype spaces.}
	\label{fig:spiral}
\end{figure}

In order to characterize phenotypes that are stable under the dynamics of local adptation, theorists have proposed various notions of convergence stability \citep{eshel1983evolutionary,christiansen1991conditions,geritz1998evolutionarily,leimar2009multidimensional}. One such notion---which  Leimar \citeyearpar{leimar2005evolution,leimar2009multidimensional} called ``strong convergence stability"---asserts that all directions leading toward the singular phenotype are adaptive, and all those leading away are maladaptive. In the present framework, this notion can be formalized as follows:

\begin{definition}
	A singular phenotype $x^* \in M$ is \emph{strongly convergence stable} if, for any path $\gamma: \R \to M$ with $\gamma(0)=x^*$, 
	\begin{equation}
		\label{eq:d2w}
		\frac{d \left( \omega(\dot{\gamma}(t))\right) }{dt} \Big|_{t=0}< 0.
	\end{equation}
\end{definition}

In the above definition, note that $\omega (\dot{\gamma}(0))=0$ since $\gamma(0)=x^*$ is singular. Eq.~\eqref{eq:d2w} ensures that as $t$ increases past 0, $\omega (\dot{\gamma}(t))$ changes sign from positive to negative. That is, $x^*$ is strongly convergence stable if, along any path passing through $x^*$, forward movement along this path changes from selected, $\omega (\dot{\gamma}(t))>0$, to counter-selected, $\omega (\dot{\gamma}(t))<0$, as $x^*$ is crossed.

In any local coordinate system, the left-hand side of Eq.~\eqref{eq:d2w} can be written as $\dot{\gamma}(0)^\top \, J_{x^*} \, \dot{\gamma}(0)$. It follows that the singular phenotype $x^*$ is strongly convergence stable if and only if $\vv^\top \left(J_{x^*}\right) \vv <0$ for all nonzero $\vv \in TM_{x^*}$, which itself is equivalent to $J_{x^*}+J_{x^*}^\top$ being negative definite. In words, strong convergence stability means that any direction $\vv$ that a path might take from $x^*$ is opposed by local adaptation. This condition was previously identified by Leimar \citeyearpar{leimar2005evolution,leimar2009multidimensional} as being equivalent to his definition of strong convergence stability (in the case that $J_{x^*}$ has full rank, as is assumed here). Thus the definition of strong convergence stability above is equivalent to Leimar's.

\cite{leimar2009multidimensional} also showed that strongly convergence stable phenotypes are asymptotically stable under the canonical equation of adaptive dynamics for any mutation kernel. One might then conjecture that a strongly convergence stable phenotype $x^*$ cannot be escaped by any locally adaptive path. Indeed, what direction could such a path go in, if all directions away from $x^*$ are maladative? The answer, discovered by \cite{leimar2001evolutionary}, is that a path can spiral away from $x^*$, constantly changing direction rather than traveling in any single direction. An example on $\R^2$ is given by the invasion fitness function
\begin{equation}
	\label{eq:wspiral1}
	w \left(x_1^\rM, x_2^\rM; x_1^\rR, x_2^\rR \right)
	= \frac{1}{2} \left(-(x_1^\rM)^2 -(x_2^\rM)^2 +(x_1^\rR)^2+(x_1^\rR)^2 \right) - x_1^\rM x_2^\rR + x_2^\rM x_1^\rR,
\end{equation}
with corresponding selection differential
\begin{equation}
	\omega = (-x_1 - x_2) dx_1 + (x_1 - x_2) dx_2.
\end{equation}
The origin $x^*=(0,0)$ is singular, and it is straightforwardly checked that $J_{x^*} + J_{x^*}^\top$ is negative definite, so $x^*$ is strongly convergence stable. Yet the origin can be escaped, for example, by the spiral path
\begin{equation}
	\label{eq:spiral1}
	\gamma(t) = \begin{pmatrix} -e^{t/2} \cos t \\ e^{t/2} \sin t \end{pmatrix}.
\end{equation}
This escape path, illustrated in Figure \ref{fig:spiral}(a), is locally adaptive, yet cannot be a solution to the canonical equation of adaptive dynamics, as this would contradict Leimar's \citeyearpar{leimar2009multidimensional} result.

\subsection{Absolute convergence stability}

To preclude such spiral escapes, and possibly other means of escape yet to be discovered, Leimar \citeyearpar{leimar2001evolutionary,leimar2009multidimensional} introduced a stronger stability notion: ``Let us define absolute convergence stability of a point to mean that all conceivable gradualistic, adaptive paths starting near the point will converge to it." 

In the present framework, the above definition is too strong. Even in one dimension, it is possible for a locally adaptive path to draw ever closer to a singular phenotype, while still remaining more than a fixed positive distance away from it. An example is given by the invasion fitness function $w(x^\rM, y^\rM) = - (x^\rM)^2 + (x^\rR)^2$ on $\R$, with corresponding selection differential $\omega_x = -2x \, dx$. The phenotype $x^*=0$ is singular, and a path is locally adaptive if and only if it decreases the distance to $x^*$ at all times. Yet $\gamma(t) = 1+e^{-t}$, which is locally adaptive, remains at least one unit away from $x^*=0$. Similar counterexmples can be constructed for any singular phenotype, no matter its other stability properties.

In light of such counterexamples, it is preferable in our framework to define strong convergence stability in terms of adaptation functions:

\begin{definition}
	The singular phenotype $x^*$ is \emph{absolutely convergence stable} if there is a neighborhood $U$ of $x^*$ and an adptation function $f:U \to \R$ that has a unique maximum at $x^*$.
\end{definition}

\cite{leimar2009multidimensional} showed that, for singular phenotype $x^*$ to be absolutely convergence stable, it is necessary that $J_{x^*}$ be symmetric and negative definite, and it is sufficient that there exist functions $h,f:U \to \R$, where $U$ is some neighborhood containing $x^*$, such that $h$ is strictly positive, $f$ has a unique maximum at $x^*$, and $\omega = h \, df$. (The conditions in 
\citealp{leimar2009multidimensional} appear somewhat differently, because Leimar used the selection gradient rather than selection differential, and did not assume that $J_{x^*}$ has full rank, as is assumed here.) 

Leimar's work left open the question of finding conditions that are simultaneously necessary and sufficient for absolute convergence stability. The following theorem resolves this question, in  dimensions other than two:

\begin{theorem} 
	\label{thm:absolute}
	Suppose $M$ has dimension $n \ne 2$. A singular phenotype $x^* \in M$ is absolutely convergence stable if and only if  $x^*$ is strongly convergence stable and Condition \eqref{eq:integrable} holds in some neighborhood of $x^*$.
\end{theorem}

The proof (Appendix \ref{app:absolute}) is again a direct application of a well-known result in differential topology, this time due to \cite{reeb1952certaines}. Another result of \cite{reeb1952certaines} shows that $J_{x^*}$ is symmetric if Condition \eqref{eq:integrable} holds. With these results, absolute convergence stabililty of a singular phenotype $x^*$ can be straightforwardly verified (except in dimension two) by checking Eq.~\eqref{eq:ijk} along with negative definiteness of $J_{x^*}$. 

Interestingly, for 2-dimensional phenotype spaces, Condition \eqref{eq:integrable} and strong convergence stability do \emph{not} imply absolute convergence stability. A counterexample on $M=\R^2$ is given by the invasion fitness function 
\begin{equation}
	\label{eq:wcounter}
	w(x_1^\rM, x_2^\rM; x_1^\rR, x_2^\rR)
	= \left((x_1^\rR)^2 + (x_2^\rR)^2 \right) \left(1 - x_1^\rM x_2^\rR + x_2^\rM x_1^\rR \right) - \left((x_1^\rM)^2 + (x_2^\rM)^2 \right).
\end{equation}
The corresponding selection differential is
\begin{equation}
	\omega = \left(-2x_1 -x_2 (x_1^2 + x_2^2)  \right) dx_1
	+ \left(-2x_2 + x_1 (x_1^2 + x_2^2)  \right) dx_2.
\end{equation}
This invasion fitness function has a singular phenotype $x^*$ at the origin, which is strongly convergence stable. Condition \eqref{eq:integrable} is satisfied, as it always is in two dimensions. Yet escape from $x^*$ is still possible, for example, by the locally adaptive path
\begin{equation}
	\label{eq:gcounter}
	\gamma(t) = \begin{pmatrix}
		2e^t \cos \left(-e^{-2t} \right) \\ 2e^t \sin \left(-e^{-2t} \right)
	\end{pmatrix}.
\end{equation}
This example is illustrated in Figure \ref{fig:spiral}(b).

The two-dimensional case is related to the problem of detecting whether a singular point of a 2D dynamical system is a center of cyclical trajectories or a focus of spiral trajectories. This problem dates back to \cite{poincare1881memoire} and is still subject to active research \citep{dumortier2006qualitative,popa2021center,garcia2026new}. Determining necessary and sufficient conditions for absolute convergence stability in two dimensions may be a similarly rich mathematical question. However, there is no particular biological reason to focus on the two-dimensional case. On the contrary, the phenotype spaces relevant to evolutionary biology arguably have very high dimension \citep{gavrilets2004fitness}.

\section{Discussion}

Mathematical models of evolution are usually predictive in nature. Given a set of parameters and initial conditions, the typical output of mathematical model is either a deterministic prediction or a probability distribution over possible outcomes. Yet both observation \citep{gould1989wonderful} and theory \citep{day2012computability,doebeli2014chaos} suggest that the predicitability of evolution is inherently limited. In light of these limitations, one alternative is to shift focus from what \emph{will} happen to what \emph{can} happen; that is, to ``the topology of the possible" \citep{stadler2001topology}.

The present framework applies this frame shift to long-term phenotypic evolution. It asks, ``Can you get there from here?" And---unlike the response given to many a Boston tourist---the answer is very often yes. In phenotype spaces of dimension three or more, unless the integrability condition \eqref{eq:integrable} is satisfied (a non-generic case), it is generally possible for evolutionary adaptation to lead from any given phenotype to any other.
 
\subsection{Differential topoology meets evolutionary biology}

The meeting of two fields is a joyous occasion. Beyond its standard mathematical toolkit of dynamical systems and stochastic processes, evolutionary theory has benefited from connections drawn to information theory \citep{adami2012use,barton2026evolution,mcgee2026efficiency}, graph theory \citep{lieberman2005evolutionary}, computability theory \citep{day2012computability}, group theory \citep{taylor2011inclusive,mcavoy2015structural,allen2023symmetry}, point-set topology \citep{stadler2001topology}, and computational complexity theory \citep{ibsen2015computational}. Differential forms, meanwhile, have been fully integrated into the language of modern physics \citep{frankel2012geometry}, and the question of their integrability is central to the economic theory of revealed preference \citep{houthakker1950revealed,samuelson1950problem}. 

Here, a differential form (the selection differential) arises naturally as a way of quantifying the selective pressure on small mutations from a given phenotype. Unlike differential equations or vector fields, differential forms do not specify a particular direction, but rather evaluate all possible directions. This is consistent that the motivating principle that natural selection does choose one direction of change, but favors some directions and disfavors others.

Differential forms, and other tools of differential topology, also have the advantage of not depending on the choice of coordinate system. In the context of long-term evolution, a coordinate system amounts to a choice of phenotypic traits, along with measurements used to quantify them. For example, one might quantify the body dimensions of a fish by its length and width. But one might obtain the same information from mass and circumference, or any one of many possible complementary pairs of measurements. If each pair of measurements maps out the same space of phenotypes, the outcomes of our theory should not depend on which pair is used. Indeed, as \cite{lewontin1978adaptation} pointed out, the choice of what to identify as a trait (let alone how to quantify it) reflects our human judgments of what is relevant to selection and convenient to measure. Replacing a collection of quantified traits with an arbitrary phenotype manifold follows the principle that the phenotype itself is what matters for selection, regardless of how we choose to parameterize it.



\subsection{Does evolution optimize?}

The idea of evolution as a local optimization process traces at least as far back as Wright's \citeyearpar{wright1932roles} metaphor of an adaptive landscape. This viewpoint has both staunch defenders \citep{maynardsmith1978optimization,parker1990optimality,grafen2008simplest} and ardent critics  \citep{pierce1987eight,quenette1992does,edwards2007maximisation,heifetz2007maximize,metz2008optimise,birch2016natural}. What evolution optimizes is taken in different contexts to be reproductive fitness, inclusive fitness, energy intake, or energy expenditure. While phenomena such as Red Queen cycles \citep{dieckmann1995evolutionary} and chaos \citep{dercole2010chaotic,doebeli2014chaos} make clear that optimization cannot always occur, supporters maintain that the insights yielded by optimization modles are nevertheless useful in many contexts \citep{parker1990optimality}. A related claim is that natural selection leads organisms to act as if they are attempting to maximize fitness or inclusive fitness, even if these quantities are not maximized at the population level \citep{grafen2008simplest,okasha2018agents}. 

The results here help to clarify the conditions under which optimization approaches are mathematically justified. These conditions depend strongly on the dimensionality of phenotype space, which quantifies the number of distinct axes along which phenotypes may vary. For a single quantitative trait evolving on its own, it is always possible to find a quantity that is maximized by local adaptation. The same argument can apply to multiple evolving traits if the fitness effects of each trait are independent of each other. With two coevolving interdependent traits (i.e., a two-dimensional phenotype space), adaptation may lead to increase in some quantity over parts---but not necessarily the whole---of phentype space. But with three or more interdependent coevolving traits, optimization occurs only in the nongeneric case that Condition \eqref{eq:integrable} holds.

For real organisms, the dimensionality of phenotype space is likely very high. The question then is how independent or interdependent the various dimensions of possible phenotypic change are in their fitness effects. If interdependent, the results here suggest that evolution typically does not lead to optimization. Other theoretical approaches \citep{gavrilets2004fitness,day2012computability, doebeli2014chaos} also suggest that evolution in high-dimensional spaces rarely optimizes. These conclusions apply not only to trait optimization at the population level, but also to ``as-if" maximization at the individual level \citep{grafen2008simplest,okasha2018agents}, to the extent that ``propensity to act as if trying to maximizing fitness" (or  another objective function) is itself a quantifiable trait.

\subsection{How predictable is evolution?}

The results here challenge not only the capacity of evolution to optimize, but also our own capacity to predict evolution's course. According to Theorem \ref{thm:access}, in the genereic case that Condition \eqref{eq:integrable} holds at only an isolated set of points (or none at all), there is a locally adaptive path leading from any phenotype to any other. Combining with Theorem \ref{thm:adaptfunc}, we obtain, roughly, that evolution either monotonically increases some quantity, or else can ultimately lead anywhere. This result is similar in spirit---although very different in formalism---to a result of \cite{day2012computability} that the outcome of evolution is computable if and only if there is some quantity that evolution always increases. 

Of course, this lack of predictability comes from assuming nothing about mutations other than that they are rare and incremental. Put another way, the formalism allows for a ``Darwinian demon" (akin to Maxwell's demon, in a metaphor proposed by \citealp{leimar2001evolutionary}) to choose any sequence of mutations leading a population down its desired locally adaptive path. In this light, it is remarkable that any definitive predictions can be made at all, even under the restrictive assumptions of Theorem \ref{thm:absolute}. Placing additional assumptions on the mutation process yields more predictive power. For example, if the mutation kernel is assumed to be symmetric and positive definite at each phenotype, then strong convergence stability suffices for a singular phenotype to be inescapable \citep{leimar2009multidimensional}. Imposing a particular kernel leads to a single trajectory for evolution, determined by the canonical equation of adaptive dynamics \citep{dieckmann1996dynamical}.

\subsection{Extensions}

The present framework assumes that both the invasion fitness function and all locally adaptive paths are smooth. Smoothness of the invasion fitness function is reasonable, since it is plausible that small changes in phenotype lead to small changes in reproductive fitness. However, this justification for smoothness does not apply to locally adaptive paths, which are driven by the appearance and fixation of random mutations. Some combinations of the rare mutation, small mutational step, and large population limits lead asymptotically to smooth paths, characterized by the canonical equation of adaptive dynamics \citep{ChampagnatUnifying,baar2017stochastic}. But other combinations of these limits lead instead to diffusion processes \citep{champagnat2007evolution}, whose sample paths are continuous but nowhere differentiable. 

Fortunately, the main results of this work are likely generalizable to the case of non-smooth paths. Indeed, the definition of adaptation functions can be restated without reference to paths at all ($f:M \to \R$ is an adptation function if $df_x(\vv)$ has the same sign as $\omega_x(\vv)$ for all $x \in M$ and $\vv \in TM_x$). Theorems \ref{thm:adaptfunc} and \ref{thm:absolute} remain valid with this new definition. Theorem \ref{thm:access} appears likely to generalize to non-differentiable locally adaptive paths, assuming that such paths can be satisfactorily defined. Overall, Condition \eqref{eq:integrable} still determines whether adaptation increases some quantity or allows any phenotype to be accessed from any other.

Another possibility not addressed here is that a locally adaptive path might branch via disruptive selection, leading to two subpopulations evolving along different paths. According to adaptive dynamics theory \citep{geritz1998evolutionarily}, such branching occurs at singular phenotypes that are strongly convergence stable but not evolutionarily stable. Because they involve the notion of evolutionary stability, the conditions for branching must depend on features of the invasion fitness function not captured by the selection differential. Identifying the conditions for eovlutionary branching within this framework, and expressing them in coordinate-free language, will be an important topic for future work. 

Ultimately, of course, the idea that a population follows a single adaptive path through phenotype space is only an approximation. In truth, each organism in a population has its own phenotype. The invasion fitness function is also an approximation, since the selective landscape for a new phenotype may depend on the entire collection of resident phenotypes. For evolutionary processes on $\R^n$ with a given mutation kernel, the canonical equation of adaptive dynamics has been fully derived from microscopic population dynamics under appropriate limits \citep{ChampagnatUnifying,baar2017stochastic}. A significant but worthy project would be to generalize these derivations to arbitrary smooth manifolds.

\subsection{Outlook}

In order to characterize what is likely to happen in evolution, we must first understand what is possible. This work develops mathematical theory for such understanding, under the constraints of rare, local mutation and natural selection. The tools and classical theorems of differential topology turn out to have remarkable power in this setting. However, the present work barely touches the rich library of results and techniques from differential topology that could be applied to evolutionary theory. Much more of this possibility space remains to explore. 

\paragraph{Acknowledgments} I am grateful to Troy Day, Patrick Forber, Aaron King, Derek Skillings, and Rory Smead for conversations that helped inspire this work.

\paragraph{Funding} This work was supported by grant \#63454 from the John Templeton Foundation. My participation in the workshop on ``Evolutionary games: mathematical theory and biological insights” was funded by the National Institute for Theory and Mathematics in Biology through the National Science Foundation (grant \#DMS-2235451) and the Simons Foundation (grant  \#MP-TMPS-00005320).

\paragraph{AI usage statement} Claude Sonnet 5.5 was used to identify results and references from the mathematical literature regarding integrability conditions near singular points. All references identified this way and used in this manuscript were consulted in their original form by the author. 

\appendix
\numberwithin{equation}{section}

\section{Differential forms for the evolutionary biologist}
\label{app:difftop}

Here I introduce the basic theory of differential forms as used in this work. My hope is to make these tools comprehensible to readers without prior background in differential topology, as well as to stimulate interest in futher applications of differential forms to evolutionary biology. Of course, a comprehensive introduction is not possible in this space. A particularly friendly introduction to differential forms is provided by \cite{bachman2012geometric}; other excellent references are  \cite{flanders1963differential}, \cite{spivak1979diffgeo}, \cite{guillemin2010differential}, and \cite{munkres2018analysis}.

\subsection{Smooth manifolds}
\label{app:manifolds}

A manifold is a topological space that is locally equivalent to Euclidean space $\R^n$ around every point. The appropriate notion of equivalence here is \emph{homeomorphism}. A homeomorphism between two topological spaces $X$ and $Y$ is a continuous, invertible function $f:X \to Y$, whose inverse is also continuous. If such a homeomorphism exists, $X$ and $Y$ are called \emph{homeomorphic} and are equivalent as topological spaces.

An $n$-dimensional manifold $M$ is a topological space with the property that, for every point $x \in M$, there is an open set $U \subseteq M$ containing $x$ that is homeomorphic to an open ball $B \subseteq \R^n$. Such a homeomorphism $f:U \to B$ is called a \emph{local coordinate chart}, in that it imposes a system of local coordinates $(x_1, \ldots, x_n)$ on $U$. Given two such charts $f:U \to B$ and $g:U'\to B'$, the composition $f \circ g^{-1}: g(U\cap U') \to f(U \cap U')$, where defined, represents a change in local coordinates on the overlap $U \cap U'$. 

A function $f:\R^m \to \R^n$ is \emph{smooth} if each component of $f$ has continuous derivatives to all orders in all combinations of coordinates. A $n$-dimensional manifold $M$ is smooth if its local coordinate charts can be chosen so that all coordinate changes are smooth. For two smooth manifolds $M$ and $N$, the function $f:M \to N$ is called smooth if its coordinate representation in any pair of local coordinate charts on $M$ and $N$ is smooth. All functions considered in this work are smooth unless otherwise specified, although many of the results can be extended to functions with only finitely many derivatives.

A smooth homeomorphism is called a \emph{diffeomorphism}. Two smooth manifolds that can be mapped to each other by  diffeomorphism are called \emph{diffeomorphic}, and are equivalent from the perspective of differential topology.  A \emph{neighborhood} in a smooth manifold is a subset that is diffeomorphic to an open ball in $\R^n$. 

\subsection{Tangent vectors}
\label{app:tangent}

At each point $x$ in a smooth manifold $M$, there is a \emph{tangent space}, $TM_x$, a vector space of the same dimension as $M$. The tangent space generalizes the notions of tangent line and tangent plane from differential calculus.  For any local coordinate system $(x_1, \ldots, x_n)$ around $x$, the tangent space $TM_x$ has an orthonormal basis $\ve_1, \ldots, \ve_n$, with each $\ve_i$ being the unit vector in the direction of increasing $x_i$ (as other coordinates are held constant). 

$TM_x$ can be understood as the space of all possible tangent vectors to paths as they move through $x$. That is, if $\gamma:\R \to M$ is a smooth mapping with $\gamma(0)=x$, the derivative  $\dot{\gamma}(0)$ is a tangent vector in $TM_x$. Any element of $TM_x$ can be represented (non-uniquely) in this way. If $\gamma$ is written in local coordinates as $\gamma(t) = (\gamma_1(t), \ldots, \gamma_n(t))$, the tangent vector at $x$ can be expressed as $\dot{\gamma}(0) = \sum_{i=1}^n \dot{\gamma}_i(0) \, \ve_i \in TM_x$.

A \emph{vector field} $X$ on $M$ consists of a tangent vector $X_x \in TM_x$ at each point $x \in M$, such that, in any local coordinate system, the components of $X_x$ vary smoothly with $x$.

\subsection{Differential 1-forms}
\label{app:forms}

\paragraph{Definition and coordinate expression} A \emph{differential 1-form} assigns, to each point $x \in M$, a linear function on the tangent space $TM_x$. The value of a 1-form $\alpha$ on a vector $\vv \in TM_x$ at a point $x \in M$ is denoted $\alpha_x(\vv)$. In a local coordinate system $(x_1, \ldots, x_n)$ on a neighborhood $U \subseteq M$, a differential 1-form $\alpha$ can be uniquely expressed in the form
\begin{equation}
	\label{eq:1form_coords}
	\alpha = a_1 \, dx_1 + \ldots + a_n \, dx_n.
\end{equation}
Above, $a_1, \ldots, a_n:U \to \R$ are smooth functions, and the $dx_i$ are themselves differential 1-forms on $U$ satisfying $dx_i(\ve_i) = 1$ and  $dx_i(\ve_j) = 0$ for $i \ne j$. If $\vv \in TM_x$ is expressed in the coordinate basis vectors as $\vv = v_1 \ve_1 + \ldots + v_n \ve_n$, then 
\begin{equation}
	\alpha_x(\vv) = a_1(x)\, v_1 + \ldots + a_n(x)\, v_n.
\end{equation}

\paragraph{Differential of a function} For any smooth function $f:M \to \R$, the \emph{differential} (also called \emph{exterior derivative}) of $f$ is a 1-form defined by the property that, for any smooth mapping $\gamma:\R \to M$ and each $t \in \R$,
\begin{equation}
	df_{\gamma(t)}(\dot{\gamma}(t)) = \frac{d}{dt}f(\gamma(t)).
\end{equation}
At each point $x\in M$, $df_x(\vv)$ gives the directional derivative of $f$ in direction $\vv \in TM_x$. In local coordinates on a neighborhood $U$, the differential can be expressed as
\begin{equation}
	df = \sum_{i=1}^n \frac{\partial f}{\partial x_i} \, dx_i.
\end{equation} 
Note that each $dx_i$ is itself the differential of the coordinate function $x_i:U \to \R$.

\subsection{Differential 2-forms}

\paragraph{Definition and properties} A differential 2-form $\alpha$ assigns, to each $x \in M$, a bilinear, skew-symmetric function $\alpha_x$ on $TM_x \times TM_x$. Bilinear means linear in each argument. Skew-symmetric means that $\alpha_x(\vw, \vv)=-\alpha_x(\vv, \vw)$ for each point $x \in M$ and tangent vectors $\vv, \vw \in TM_x$. In particular, $\alpha_x(\vv, \vv)=0$ for all $\vv \in TM_x$. 

\paragraph{Wedge product of 1-forms} One way to construct 2-forms is via the wedge product (also known as exterior product). The \emph{wedge product} of 1-forms $\alpha$ and $\beta$ is the 2-form $\alpha \wedge \beta$ defined by
\begin{equation}
	\label{eq:wedge1}
	\left(\alpha \wedge \beta \right)_x (\vv, \vw) =  \alpha_x(\vv) \beta_x(\vw) - \alpha_x(\vw) \beta_x(\vv),
\end{equation}
for each $x \in M$ and $\vv, \vw \in TM_x$.
The wedge product of 1-forms is itself bilinear and skew-symmetric, in that $\beta \wedge \alpha = - \alpha \wedge \beta$. 

\paragraph{Coordinte basis for 2-forms} In a given local coordinate system on a neighborhood $U \subseteq M$, the wedge products of coordinate differentials, $dx_i \wedge dx_j$ for $i<j$ form a basis for the 2-forms on $U$. This means that any 2-form $\alpha$ can be uniquely expressed in these local coordinates as 
\begin{equation}
	\label{eq:2form_coords}
	\alpha = \sum_{1 \le i < j \le n} a_{ij} \, dx_i \wedge dx_j,
\end{equation}
for some smooth functions $a_{ij}:U \to \R$. The stipulation $i<j$ is needed to avoid redundancy, since skew-symmetry implies that $dx_i \wedge dx_j = - dx_j \wedge dx_i$ and in particular $dx_i \wedge dx_i =0$.

\paragraph{Exterior derivative of a 1-form} Another way to contruct 2-forms is as the exterior derivative of a 1-form. For a 1-form $\alpha$, expressed in local coordinates as in Eq.~\eqref{eq:1form_coords}, the \emph{exterior derivative} is a 2-form, denoted $d \alpha$,  given in these same coordinates by
\begin{align*}
	d\alpha & = 
	\sum_{i=1}^n \sum_{j=1}^n \frac{\partial a_i}{\partial x_j} \, dx_j \wedge dx_i\\
	& = \sum_{1 \le i < j \le n} \left(\frac{\partial a_j}{\partial x_i} - \frac{\partial a_i}{\partial x_j}  \right) dx_i \wedge dx_j.
\end{align*}

\subsection{Differential $k$-forms}

Having defined 1-forms and 2-forms, we can now generalize to $k$-forms for any $k \ge 0$. (The highest-order form used in this work is the 3-form $\omega \wedge d\omega$.)

\paragraph{Definition and properties} A differential $k$-form assigns, to each $x \in M$, a real-valued function of $k$ vectors in $TM_x$, which is linear in each argument and skew-symmetric. Here, skew-symmetry means that if any two input arguments are interchanged, the value is negated. In particular, the value of a $k$-form is zero if any argument is repeated, or more generally, if the arguments are linearly dependent. Because of this, the highest-order nonzero forms are $n$-forms. A smooth function $f:M \to \R$ can itself be regarded as a 0-form.

\paragraph{Wedge product} The wedge product, defined above for 1-forms, extends to forms of any order. The wedge product of a $k$-form $\alpha$ and an $\ell$-form $\beta$ is a $(k + \ell)$-form $\alpha \wedge \beta$. The simplest way to characterize the wedge product is through its properties: it is linear in each argument and associative, meaning that $(\alpha \wedge \beta) \wedge \delta =  \alpha \wedge (\beta \wedge \delta)$. The wedge product also satisfies the skew-symmetry property that, if $\alpha$ is a $k$-form and $\beta$ is an $\ell$-form, then $\beta\wedge \alpha = (-1)^{k\ell} \alpha \wedge \beta$. These properties, together with Eq.~\eqref{eq:wedge1} for 1-forms, completely characterize the wedge product. 

\paragraph{Coordinate basis} Generalizing from the coordinate expressions \eqref{eq:1form_coords} and \eqref{eq:2form_coords} for 1-forms and 2-forms, respectively, within a local coordinate system on a neighborhood $U \subseteq M$, any $k$-form $\alpha$ on $U$ can be uniquely written as 
\begin{equation}
	\alpha = \sum_{1 \le i_1 < \ldots < i_k \le n} a_{i_1 \ldots i_k}\,  dx_{i_1} \wedge \ldots \wedge dx_{i_k},
\end{equation}
where the coefficients $a_{i_1 \ldots i_k}: U \to \R$ are smooth functions.

As an example of the wedge product in coordinate bases,  suppose a 1-form $\alpha$ and 2-form $\beta$ are written in local coordinates as
\begin{equation}
	\alpha = \sum_{i=1}^n a_i \, dx_i, \qquad \beta = \sum_{j=1}^n \sum_{k=1}^n b_{jk} \, dx_j \wedge dx_k.
\end{equation}
Then, applying linearity, associativity, and skew-symmetry, their wedge product has the coordinate expression
\begin{align}
	\nonumber
	\alpha \wedge \beta & = \sum_{i=1}^n \sum_{j=1}^n \sum_{k=1}^n \left( a_i b_{jk} \right) dx_i \wedge dx_j \wedge dx_k\\
	\nonumber
	& = \sum_{1 \le i < j < k \le n} \big(a_i (b_{jk}-b_{ki})
	+ a_j (b_{ik} - b_{ki})\\ 
	\label{eq:2wedge1}
	& \qquad  + a_k (b_{ij}- b_{ji}) \big) \,
	dx_i \wedge dx_j \wedge dx_k.
\end{align}
This example will be used in Appendix \ref{app:ijk},

\paragraph{Exterior derivative} Again generalizing from 0-forms (i.e.,~functions) and 1-forms, the exterior derivative of a $k$-form $\alpha$ is a $(k+1)$-form, denoted $d\alpha$. The exterior derivative is additive, $d \left(\alpha + \beta\right) = d \alpha + d\beta$, and satisfies a modified product rule: if $\alpha$ is a $k$-form and $\beta$ is an $\ell$-form, then 
\begin{equation}
	\label{eq:dwedge}
	d(\alpha \wedge \beta) = (d\alpha) \wedge \beta + (-1)^k \alpha\wedge (d\beta).
\end{equation}
The exterior of derivative of a 0-form (function) $f$ is its differential, $df$. Applying Eq.~\eqref{eq:dwedge} to the product of $f$ with a $k$-form $\alpha$, we obtain 
\begin{equation}
	\label{eq:dfalpha}
	d(f \alpha) = (df) \wedge \alpha + f \, d\alpha.
\end{equation}
The properties developed above suffice to determine the exterior derivative of any $k$-form. 

\subsection{Closed and exact forms}
\label{app:closedexact}

A differential $k$-form $\alpha$ is \emph{closed} if $d\alpha = 0$, and is \emph{exact} if $\alpha = d\beta$ for some $(k-1)$-form $\beta$. Every exact form is closed; that is to say, $d(d\alpha)=0$ for any differential form $\alpha$. This follows  from the symmetry of mixed partials ($\frac{\partial f}{\partial x \partial y} = \frac{\partial f}{\partial y \partial x}$) and skew-symmetry of the wedge product. 

The converse is not true in general: Not every closed form is exact. For example, the 1-form $-x_z \, dx_1 + x_1 \, dx_2$ is closed on the unit circle $x_1^2 + x_2^2 = 1$, but is not the exterior derivative of any 1-form on the unit circle. However, if one looks only at a neighborhood of a manifold $M$, then closedness and exactness are equivalent. This is a foundational result called the Poincar\'{e} lemma:

\begin{theorem}[Poincar\'{e} lemma]
	On any manifold that is diffeomorphic to an open ball in $\R^n$, every closed $k$-form is exact.
\end{theorem}

\subsection{Riemannian metrics}
\label{app:Riemann}

A Riemannian metric provides a notion of inner product (i.e.,~dot product) on the tangent spaces of a manifold, from which one can define basic geometric notions like lengths and angles. However, on a given smooth manifold there are infinitely many non-equivalent Riemannian metrics one could impose, and in general none of them are  canonical or preferred. The main results of this work do not use or assume any Riemannian metric. Riemannian metrics are only invoked in Appendix \ref{app:AD}, where they arise from the mutation kernel and are used to develop a coordinate-free version of the canonical equation of adaptive dynamics. 

\paragraph{Definition and properties} On a manifold $M$, a Riemannian metric $g$ assigns, to each $x \in M$, a bilinear, symmetric, positive-definite function $g_x$ on $TM_x \times TM_x$. This function plays the role of inner (dot) product on $TM_x$. Symmetry means that $g_x(\vv,\vw) = g_x(\vw,\vv)$, and positive-definiteness means $g_x(\vv,\vv)>0$ for all $\vv \ne \mathbf{0}$. In local coordinates, a Riemannian metric can be expressed in the  form $g_x(\vv,\vw) = \vv^\top \mathbf{G}_x \vw$, where $\mathbf{G}_x$ is a symmetric, positive-definite matrix whose  entries vary smoothly with $x$.

\paragraph{Musical isomorphism} A Riemannian metric induces a duality relationship between vector fields and 1-forms, known as the \emph{musical isomorphism}. If $X$ is a vector field on $M$, then the mapping $\vv \mapsto g(X,\vv)$, for any $x \in M$ and $\vv \in TM_x$, is a 1-form on $M$. We call this 1-form $X^\flat$ (``$X$-flat"). Conversely, for any 1-form $\alpha$, there is a unique vector field $\alpha^\sharp$ (``$\alpha$-sharp") such that for each $x \in M$ and $\vv \in TM_x$, $\alpha(\vv) = g(\alpha^\sharp,\vv)$. 

In Appendix \ref{app:AD} we use the following coordinate expression for $\alpha^\sharp$: If the 1-form $\alpha$ is given in local coordinates as $\alpha = a_i \, dx_i$, then 
\begin{equation}
	\label{eq:asharp}
	\alpha^\sharp_x = \mathbf{G}_x^{-1} \begin{pmatrix} a_1(x) \\ \vdots \\ a_n(x)  \end{pmatrix} \in TM_x.
\end{equation}
This can be readily verified by computing $g(\alpha^\sharp,\vv)$ in local coordinates, for arbitrary $\vv \in TM_x$, and showing the result is equal to $\alpha_x(\vv)$.

\section{Mathematical proofs}

\subsection{Equivalence of integrability conditions}
\label{app:ijk}

\begin{proposition}
	Condition \eqref{eq:integrable1} is equivalent to Eq.~\eqref{eq:ijk} holding, in any local coordinate system,  for all triples of distinct indices $i,j,k \in \{1, \ldots, n\}$. 
\end{proposition}

\begin{proof}
In any local coordinate system, the exterior derivative of $\omega$ is given by
\begin{align*}
	d \omega & = \sum_{j=1}^n \sum_{k=1}^n \frac{\partial}{\partial x_j} \left(\frac{\partial w}{\partial x_k^\rM}\Big|_{x^\rM=x^\rR=x}\right) \, dx_j \wedge dx_k\\
	& = \sum_{j=1}^n \sum_{k=1}^n \left(\frac{\partial^2 w}{\partial x_j^\rM \partial x_k^\rM} + \frac{\partial^2 w}{\partial x_j^\rR \partial x_k^\rM} \right)\bigg|_{x^\rM=x^\rR=x} \, dx_j \wedge dx_k.
\end{align*}
The mutant-mutant derivatives $\frac{\partial^2 w}{\partial x_i^\rM \partial x_j^\rM}$ cancel out due to skew-symmetry of the wedge product, leaving
\begin{equation*}
	d \omega = \sum_{j=1}^n \sum_{k=1}^n \left( \frac{\partial^2 w}{\partial x_k^\rM \partial x_j^\rR } \right)\bigg|_{x^\rM=x^\rR=x} \, dx_j \wedge dx_k.
\end{equation*}
Now computing $\omega \wedge d\omega$ according to  Eq.~\eqref{eq:2wedge1}, we obtain that the coefficient of $dx_i \wedge dx_j \wedge dx_k$ for $i<j<k$ is the negation of the  left-hand side of Eq.~\eqref{eq:ijk}. So $\omega \wedge d\omega = 0$ if and only if Eq.~\eqref{eq:ijk} holds for all triples of distinct indices. 
\end{proof}

\subsection{Proof of Theorem \ref{thm:adaptfunc}}
\label{app:adaptfunc}

The proof of Theorem \ref{thm:adaptfunc} is a direct application of the Frobenius Integrability Theorem. The version used here can be found in Chapter 7.3 of \cite{flanders1963differential}.

\begin{theorem*}[Frobenius Integrability Theorem, codimension-one case]
	Let $U$ be a neighborhood of a smooth manifold $M$. Let $\alpha$ be a 1-form on $M$ with no singular points in $U$. Then $\alpha \wedge d\alpha = 0$ if and only if there exist functions $h,f: U \to \R$ with $h$ strictly positive and $\alpha= h \, df$.
\end{theorem*}

Applying this theorem to the present context, we immediately obtain that, on any neighborhood $U$ of $M$, Condition \eqref{eq:integrable} is equivalent to existence of $h,f: U \to \R$ with $h$ strictly positive and $\omega = h \, df$. It only remains to connect this to $f$ being an adaptation function, which is shown in the following lemma:

\begin{lemma}
	\label{lem:hdf}
	Let $U$ be a neighborhood on $M$ and $f:U \to \R$ a smooth function. Then $f$ is an adaptation function on $U$ if and only if there exists a strictly positive function $h: U \to \R
	$ such that $\omega = h \, df$.
\end{lemma}

\begin{proof}
	If $\omega = h \, df$ with $h:U \to \R$ strictly positive, then any locally adaptive path $\gamma$ within $U$ must satisfy, for all $t \in \R$,
	\begin{equation}
		\frac{df(\gamma(t))}{dt} = df_{\gamma(t)} (\dot{\gamma}(t))
		= \frac{\omega_{\gamma(t)}(\dot{\gamma}(t))}{h(\gamma(t))} > 0,
	\end{equation}
	by the definition of locally adaptive path and positivity of $h$. This shows that $f$ is an adaptation function.
	
	Conversely, let $f$ be an adaptation function on $U$. Then $df_x(\vv)$ and $\omega_x(\vv)$ must agree in sign for each phenotype $x \in U$ and each tangent vector $\vv \in TM_x$. It follows that, in any local coordinate system, at each phenotype $x$, the row vectors 
	\begin{equation}
		\begin{pmatrix} \frac{\partial f}{\partial x_1}, \ldots, 
			\frac{\partial f}{\partial x_n} \end{pmatrix} \qquad \text{and} \qquad \begin{pmatrix} \frac{\partial w}{\partial x_1^\rM}, \ldots, 
			\frac{\partial w}{\partial x_n^\rM} \end{pmatrix} \big|_{x^\rM = x^\rR = x}
	\end{equation}
	have same direction, i.e. differ from each other by a positive factor $h$ that depends only on $x$. It follows that $\omega = h \, df$. 
\end{proof}

\subsection{Proof of Theorem \ref{thm:access}}
\label{app:access}

The proof amends a classical result of Carath\'{e}odory:

\begin{theorem*}[\citealp{caratheodory1909}]
	Let $U$ be a neighborhood of a smooth manifold $M$. Let $\alpha$ be a 1-form on $M$ with no singular points in $U$. Suppose that $\alpha \wedge d\alpha \ne 0$ at some point $x \in M$. Then there is a neighborhood $U$ of $x$ such that, for every $y \in U$, there is a smooth path $\gamma$ from $x$ to $y$ with $\alpha(\dot{\gamma}(t))=0$ for all $t \in \R$.
\end{theorem*}

For modern proofs, see \cite{buchdahl1974remark} or Chapter 6.3d of \cite{frankel2012geometry}. 
In our context, $\omega(\dot{\gamma}(t))=0$ characterizes paths that are selectively neutral.  Carath\'{e}odory's theorem implies that, around any phenotype $x$ at which \eqref{eq:integrable} is violated, there is a neighborhood $U$ within which any phenotype can be reached via a selectively neutral path from $x$. Our task now is to extend this result to \emph{adaptive} paths, i.e. those for which $\omega(\dot{\gamma}(t))$ is positive rather than zero.

\begin{proof}[Proof of Theorem \ref{thm:access}]
	Suppose \eqref{eq:integrable} is violated at some phenotype $x$. By Carath\'{e}odory's theorem, there is a neighborhood $U$ of $x$ such that, for all $y \in U$, there is a smooth path $\gamma$ from $x$ to $y$ with $\omega(\dot{\gamma}(t))=0$ for all $0<t<1$. Consider a sequence $x_1, \ldots, x_m$ of points along this path, in order of increasing $t$. At each such point $x_k$, choose a direction $\vv \in TM_{x_k}$ with $\omega_{x_k}(\vv)>0$, and construct a path segment $\xi_k:[0,1] \to U$ for which $\omega(\dot{\xi}_k(t))>0$ for all $0<t<1$. Let $x_k' = \xi_k(1)$ be the endpoint of the path from $x_k$. Again by Carath\'{e}odory's Theorem, there is a path from $x_k'$ to $x_{k+1}$ along which $\omega$ vanishes. Joining all these paths together, we obtain an overall piecewise-smooth path $\varphi$ from $x$ to $y$ that alternates between neutral, $\omega(\dot{\varphi}_k(t))=0$, and adaptive, $\omega(\dot{\varphi}_k(t))>0$. By adding as many intermediate points as needed, and smoothing adjacent neutral and adaptive path segments into purely adaptive ones, we finally obtain a smooth path from $x$ to $y$ that is locally adaptive everwhere. 
\end{proof}

\subsection{Proof of Theorem \ref{thm:absolute}}
\label{app:absolute}

The proof of Theorem \ref{thm:absolute} is an application of the following theorem:

\begin{theorem*}[\citealp{reeb1952certaines}, Theorem C.I.7]
	On a manifold $M$ of dimension $n \ge 3$, let $\alpha$ be a 1-form satisfying $\alpha \wedge d\alpha = 0$, with a singularity at $x^*$. Suppose that, with $\alpha$ expressed in local coordinates as $\alpha = \sum_{i=1}^n a_i(x) dx_i$, the matrix $A_{x^*}$ with entries $\frac{\partial a_i}{\partial x_j}|_{x=x^*}$ is positive definite  (resp., negative definite). Then, in some neighborhood $U$ of $x^*$, there exist functions $h,f:U \to \R$, with $h$ strictly positive, such that $\alpha = h \, df$ on $U$ and $f$ has an isolated minimum (resp. maximum) over $U$ at $x^*$.
\end{theorem*}

An exposition of this theorem and its proof is provided by \cite{camacho2013geometric}, in their note (2) to Chapter IV.

\begin{proof}[Proof of Theorem \ref{thm:absolute}]
For the $n=1$ case, an adaptation function for any selection differential is explicitly given by Eq.~\eqref{eq:1Dadapt}. It is straightforward to show that this adaptation function has a local maximum at $x^*$ if and only if $x^*$ is strongly convergence stable.

Let us now consider the $n \ge 3$ case. Suppose $x^*$ is strongly convergence stable and Condition \eqref{eq:integrable} holds in a neighborhood $U$ of $x^*$. By another result of Reeb \citeyearpar[Proposition C.I.3]{reeb1952certaines}, symmetry of $J_{x^*}$ is jointly implied by Condition \eqref{eq:integrable}, the assumption that $J_{x^*}$ has full rank, and the stipulation $n \ge 3$. Strong convergence stability then guarantees that $J_{x^*}$ is negative definite. Applying Reeb's theorem, there exist $h,f:U \to \R$, with $h$ strictly positive, such that $\omega = h \, df$ on $U$ and $f$ has an isolated maximum over $U$ at $x^*$. Absolute convergence stability then follows from 
Lemma \ref{lem:hdf}.

Conversely, suppose $x^*$ is absolutely convergence stable. Matrix Algebra Result 2 of \cite{leimar2009multidimensional} guarantees that $J_{x^*}$ is symmetric and negative definite. If there is no neighborhood of $x^*$ within which Condition \eqref{eq:integrable} holds, it follows from Theorem \ref{thm:access} that no adaptation function can exist in any neighborhood of $x^*$, which contradicts absolutely convergence stability. Therefore, if $x^*$ is absolutely convergence stable, then $J_{x^*}$ is symmetric and negative definite and Condition \eqref{eq:integrable} holds in some neighborhood of $x^*$.
\end{proof}

\section{Adaptive dynamics on manifolds}
\label{app:AD}

Here, I briefly sketch how the canonical equation of adaptive dynamics \citep{dieckmann1996dynamical} can be generalized to arbitrary smooth manifolds and expressed in a coordinatee-free way using the language of differential geometry. I do not attempt a derivation from first principles, but instead take the canonical equation on $\R^n$ as a starting point. For derivations of the canonical equation on $\R^n$, see \cite{ChampagnatUnifying}, \cite{dercole2008analysis}, and references therein.

The canonical equation requires two ingredients: the invasion fitness function $w$ and a mutation kernel $U$. This mutation kernel assigns to each phenotype $x \in M$ a probability density $U_x$ on the tangent space $TM_x$, giving the probability of each possible vector $\vv$ of mutational change. Each probability distribution $U_x$ is assumed to be symmetric about $\mathbf{0}$, and its variance-covariance matrix $\mathbf{C}_x$ is positive definite. A standard choice is the Gaussian mutation kernel, with probability density
\begin{equation}
	\label{eq:GaussU}
	U_x(\vv) = (2\pi \det (\mathbf{C}_x))^{-n/2} e^{-\frac{1}{2}\vv^\top \mathbf{C}^{-1}_x \vv }.
\end{equation}
Given the variance-covariance matrix $\mathbf{C}_x$, the canonical equation can be written in local coordinates as 
\begin{equation}
	\label{eq:canonical}
	\begin{pmatrix} \dot{x}_1 \\ \vdots \\ \dot{x}_n \end{pmatrix} = \frac{1}{2} n(x) \mu(x) \, \mathbf{C}_{x} \begin{pmatrix} \frac{\partial w}{\partial x_1^\rM} \\ \vdots \\ \frac{\partial w}{\partial x_n^\rM}  \end{pmatrix}\Bigg|_{x^\rM=x^\rR=x}.
\end{equation}
Above, $n(x)$ and $\mu(x)$ are the equilibrium population size and per-capita mutation rate, respectively, when the resident phenotype is $x \in M$. To formulate a coordinate-independent expression of Eq.~\eqref{eq:canonical}, one can define a Riemannian metric $g$ on $M$ (see Appendix \ref{app:Riemann}), given in local coordinates by
\begin{equation}
	g_x(\mathbf{u}, \vv) = \mathbf{u}^\top \left(\mathbf{C}_x^{-1} \right) \vv, \qquad \text{for all $\mathbf{u},\vv \in TM_x$.}
\end{equation}
This Riemannian metric provides a notion of the ``size" $||\vv|| = \sqrt{g_x(\vv,\vv)}$ of a given mutational step $\vv \in TM_x$, with larger step sizes being less likely. For example, with the Gaussian kernel \eqref{eq:GaussU}, a mutational step $\vv$ has probability denisty proportional to $e^{-||\vv||^2/2}$. 

With respect to this Riemannian metric, the selection differential $\omega$ has a dual vector field $\omega^\sharp$ under the musical isomorphism (see Appendix \ref{app:Riemann}). According to Eq.~\eqref{eq:asharp}, $\omega^\sharp$ can be expressed in local coordinates as
\begin{equation}
		\label{eq:wsharp}
		\omega^\sharp_x = \mathbf{C}_{x} \begin{pmatrix} \frac{\partial w}{\partial x_1^\rM} \\ \vdots \\ \frac{\partial w}{\partial x_n^\rM}  \end{pmatrix}\Bigg|_{x^\rM=x^\rR=x}.
\end{equation}

Combining this with Eq.~\eqref{eq:canonical} leads to a coordinate-free expression for the canonical equation for adaptive dynamics on manifolds:
\begin{equation}
	\label{eq:ADsharp}
	\dot{x} = \frac{1}{2} n(x) \mu(x) \, \omega_x^\sharp.
\end{equation}
A similar result was derived by \cite{hofbauer1990adaptive}. Note that Eq.~\eqref{eq:ADsharp} does not depend on the coordinate system, but it does depend on the Riemannian metric $g$ induced by the mutation kernel $U$.   Since $n(x)$ and $\mu(x)$ are always positive, solutions to Eq.~\eqref{eq:ADsharp} follow the flow of the vector field $\omega^\sharp$. All such trajectories are locally adaptive since, at any non-singular phenoytpe $x$, $\omega_x(\omega_x^\sharp) = g_x(\omega_x^\sharp,\omega_x^\sharp) > 0$.

\bibliographystyle{plainnat}
\bibliography{refs}

\end{document}